\pdfoutput=1
\documentclass[11pt]{article}

\usepackage[a4paper,margin=2.5cm]{geometry}
\usepackage[T1]{fontenc}
\usepackage{lmodern}
\usepackage{cite}
\usepackage{amsmath,amssymb,amsfonts}
\usepackage{algorithmic}
\usepackage{graphicx}
\usepackage{textcomp}
\usepackage{xcolor}
\usepackage{listings}
\usepackage{comment}
\usepackage{minted}
\usepackage{url}
\usepackage{svg}
\usepackage{subcaption}
\usepackage{pifont}
\usepackage{booktabs}
\usepackage{tabularx}
\usepackage{array}
\usepackage[acronym]{glossaries}

\usepackage{tikz}
\usetikzlibrary{arrows.meta, positioning, shapes.geometric, fit, calc, patterns}
\usepackage{pgfplots}
\pgfplotsset{compat=1.18}
\usepgfplotslibrary{statistics}

\usepackage[hidelinks]{hyperref}

\newcommand{\lvlA}{\hspace{0.5em}}

\def\BibTeX{{\rm B\kern-.05em{\sc i\kern-.025em b}\kern-.08em
    T\kern-.1667em\lower.7ex\hbox{E}\kern-.125emX}}

\newenvironment{keywords}{\par\medskip\noindent\textbf{Keywords:}~}{\par}

\newacronym{AML}{AML}{AutomationML}
\newacronym{AR}{AR}{Application Recommendation}
\newacronym{LLM}{LLM}{Large Language Model}
\newacronym{OWL}{OWL}{Web Ontology Language}
\newacronym{RDF}{RDF}{Resource Description Framework}
\newacronym{RML}{RML}{RDF Mapping Language}
\newacronym{SHACL}{SHACL}{Shapes Constraint Language}

\title{Towards Interoperable LLM-Driven Fault Diagnosis Using Asset Administration Shells in Industry 4.0}

\author{Hesam Rezaee Ahvanouee\textsuperscript{1}, Niloofar Jafarnia\textsuperscript{1}, Franz C. Kunze\textsuperscript{1},\\
Gianluca Manca\textsuperscript{1}, Alexander Fay\textsuperscript{1}\\[1.5ex]
{\small\textsuperscript{1}Chair of Automation Technology, Ruhr University Bochum, Bochum, Germany}\\[1ex]
{\small\texttt{hesam.rezaeeahvanouee@rub.de, niloofar.jafarnia@rub.de, franz.kunze@rub.de,}}\\
{\small\texttt{gianluca.manca@rub.de, alexander.fay@rub.de}}}

\date{}

\begin{document}

\maketitle

\begin{abstract}
Fault diagnosis in industrial systems is challenged by heterogeneous data sources, evolving asset configurations, the lack of semantic consistency, and the need for interpretable and interoperable decision support throughout the asset lifecycle. To address these challenges, particularly the semantic representation and interoperability of diagnostic results, this paper proposes a large language model (LLM)-driven fault diagnosis approach based on the Asset Administration Shell (AAS), a standardized digital representation of industrial assets. An AAS-based information model, represented as a knowledge graph (KG), provides the foundation for semantic querying, contextual information retrieval, and structured reasoning in LLM-based diagnosis. Furthermore, a dedicated semantic \emph{FaultDiagnosisResult} submodel is introduced to establish a standardized semantic link between fault diagnosis results and AAS-based asset information models for interoperable integration of diagnostic findings, explanations, and recommended corrective actions. The proposed approach is evaluated through the rule-based transformation of plant information into AAS format and the automatic generation of AAS-compliant \emph{FaultDiagnosisResult} submodels using three LLMs. The results demonstrate the feasibility of rule-based transformation of plant information into a structured AAS-based KG and using LLMs to generate AAS-compliant representations of fault diagnosis results. However, substantial differences in generation quality across the three LLMs highlight the influence of model selection and underscore the importance of semantic validation in ensuring the reliability of automatically generated AAS submodels.

\end{abstract}


\section{Introduction}\label{sec:introduction}

Cyber-physical systems (CPS) in industrial environments generate time-series data through sensors primarily deployed to monitor industrial processes and component behavior. Fault detection uses these data to recognize deviations from nominal behavior as symptoms, while fault diagnosis infers from these symptoms the faulty components that cause them. Model-based diagnosis performs this inference reliably. But creating the necessary system model manually is often prohibitively expensive for complex plants~\cite{diedrich2025modeling}.

Another challenge is the interpretability of diagnostic results. Conventional interfaces often provide raw measurements or abstract alarms without explaining the affected components or root causes, potentially reducing operator trust and delaying maintenance decisions~\cite{Herwig2025,Rajaoarisoa2025}. Moreover, the lack of standardized semantic representations limits the interoperability, reuse, and traceability of diagnostic results across tools and lifecycle phases~\cite{chi2022knowledge}.

Large language models (LLMs) offer promising capabilities for generating human-readable diagnostic explanations and integrating heterogeneous information~\cite{Merkelbach2024u}. However, their application in industrial contexts remains challenging due to hallucinations and insufficient grounding in plant-specific engineering knowledge, potentially producing unreliable diagnostic statements~\cite{Ji2023}. Reported hallucination rates range from approximately $20\%$ to $58\%$~\cite{Li2023}. Furthermore, multimodal LLMs still face limitations in aligning engineering time-series data with textual and structural information~\cite{Jin2024}.

A hybrid architecture that addresses these limitations was proposed in~\cite{Kunze2026IECON}. It separates the extraction of symptoms from their interpretation. A timed automaton learned from fault-free reference runs segments the observed signals into operating states. Within each state, a rule-based deviation analysis compares the signals with a healthy reference profile and describes the residuals as qualitative patterns, such as offset, drift, or dropout, each with a severity score. These findings are stored in a knowledge graph (KG) that links each deviation to its operating state and, through the sensor and actuator semantics of the SOSA/SSN ontology, to the affected components in the plant topology taken from an Automation Markup Language (AML) model. An LLM accesses this KG through a Model Context Protocol (MCP) server and retrieves information via SPARQL queries on demand instead of receiving the graph as prompt context. Starting from the deviations, it traverses the plant topology and checks which components could explain the observed pattern along physically plausible propagation paths. A pump leakage, for instance, should cause correlated pressure and flow deviations downstream of the pump, whereas a sensor fault affects only the reading of that sensor. The result is a ranked list of root-cause hypotheses with natural-language explanations and recommended corrective actions. Since the LLM never processes raw time series and reasons only over explicitly modeled plant knowledge, the approach circumvents the modal alignment problem and grounds its hypotheses in engineering data. The method is zero-shot with respect to faults, as it uses no labeled fault data, no fault catalogue, and no fine-tuning, and reasons solely from the plant model and the deviations of a single run. On a simulated aircraft fuel system with nine fault scenarios, it achieved a top-5 root-cause accuracy of 76\%, against a chance level of 23.8\%~\cite{Kunze2026IECON}.

The architecture was, however, developed as a standalone pipeline. It reads the plant model directly from an AML file and returns its hypotheses only as natural-language text. The diagnostic results are therefore neither attached to the assets they concern nor accessible to other Industry 4.0 components, and they cannot be traced across the asset lifecycle. The Asset Administration Shell (AAS), as a core concept of Industry 4.0, addresses this need by providing a standardized digital representation of industrial assets and a unified access point to asset information across lifecycle phases~\cite{ahvanouee2025asset,industrial2023specificationP1}. AML and the AAS are complementary in this respect. AML is the established format for engineering information exchange, and AML models can either be embedded in the AAS as engineering submodels or mapped onto native AAS submodels~\cite{ahvanouee2025,AhvanoueeJESIE,AMLAAS2021}. The AAS can thereby connect engineering knowledge, operational data, and diagnostic evidence within one framework. It remains open how (a) AAS-based asset information can serve as the knowledge source for LLM-based diagnosis and how (b) the resulting diagnostic results can be returned to the AAS as interoperable, machine-readable information with the defined semantic.

This paper integrates the diagnostic architecture of~\cite{Kunze2026IECON} into the Industry 4.0 context, with the AAS as the central data layer. Symptom extraction and LLM-based reasoning remain unchanged, and the contributions concern the input and output sides of the architecture. On the input side, this paper demonstrates the feasibility of transforming the AML-based plant model presented in~\cite{Kunze2026IECON} into AAS format using rule-based methods. The engineering information is represented in the standardized \emph{AutomationEngineering}~\cite{AutomationEngineering} and \emph{TechnicalData}~\cite{TechnicalData} submodels, which also allows natively modeled AAS submodels to be used~\cite{AMLAAS2021}. Furthermore, representing AAS-compliant engineering information as a KG using existing RDF conversion methods makes the relationships between sensor and actuator semantics and the technical properties of their associated components explicit and queryable. On the output side, this paper introduces a semantic representation of fault diagnosis results through the proposed \emph{FaultDiagnosisResult} submodel. It captures root-cause hypotheses, explanations, recommended corrective actions, and provenance information in a standardized, machine-readable format, thereby linking fault diagnosis results to asset information models. In addition, an LLM-based method is proposed to automatically populate this submodel from textual diagnostic reports. Rather than conducting new diagnostic experiments, the proposed method is evaluated using three LLMs on the diagnostic reports published in~\cite{Kunze2026IECON}.

The remainder of this paper is structured as follows. Section \ref{sec:relatedwork} reviews related work and states the research gap. Section \ref{sec:approach} presents the proposed concept. Section \ref{sec:usecase} describes the implementation and Section \ref{sec:evaluation} describes the evaluation of the proposed concept and discusses the results and limitations. Finally, Section \ref{sec:conclusion} concludes the paper and discusses the future work.

\section{Related Work}\label{sec:relatedwork}
This section examines how engineering information can be made available for knowledge-graph-based diagnosis and how the resulting diagnoses can be retained as interoperable asset information.

\subsection{Plant Model Representation} 
Various formal information models have been adopted for the representation of industrial systems in diagnostic applications. AML describes physical components and their interconnections but lacks native support for graph-based queries and ontological reasoning~\cite{Goncalves.2019,Westermann2025}. In contrast, RDF/OWL provides a semantic representation of industrial information and supports SPARQL queries and SHACL validation~\cite{Westermann2025,Janowicz2019}. However, these approaches do not inherently address the lifecycle-wide management and integration of asset information and diagnostic results. 

Despite the availability of various information models, the AAS provides a standardized framework for representing assets in digital form throughout their lifecycle, facilitating the continuous integration, management, and exchange of asset-related data across different lifecycle phases~\cite{industrial2023specificationP1,AhvanoueeJESIE,ahvanouee2025}. Conceptually, an AAS is composed of multiple submodels, each describing a specific aspect, property, or function of the corresponding asset. The International Digital Twin Association\footnote{\url{https://industrialdigitaltwin.org/}} (IDTA) has developed and published various standard submodels for different engineering domains. These submodels may be deployed in AAS server applications, where the complete AAS structure and its submodels are hosted and managed. AAS data can be accessed through standardized APIs and transformed into RDF/OWL, providing SPARQL queries and SHACL validation~\cite{ahvanouee2026generative}. In particular, the \emph{AutomationEngineering}~\cite{AutomationEngineering} and \emph{TechnicalData}~\cite{TechnicalData} submodels support the integration of ECAD and P\&ID information into the AAS~\cite{schaper2025automatic}. These submodels serve as the basis for representing the plant structure, technical specifications, and interconnections of its constituent elements.

\subsection{Diagnosis of Discrete Event Systems}
Timed automata and discrete-event system formalisms have been extensively investigated for fault and anomaly diagnosis in CPS systems. Maier~\cite{maier2014online} proposed the BUTLA and OTALA algorithms, which constitute early online, passive approaches for identifying timed automata, and further introduced ANODA for anomaly detection in cyber-physical production systems (CPPS). In the context of automated diagnosis, Leite et al.~\cite{leite2022automated} developed an AutoML-based framework targeting both discrete and hybrid fault diagnosis. Bozzano et al.~\cite{bozzano2025towards} investigated time-dependent fault propagation graphs as a means of modeling and analyzing fault propagation in discrete-event systems. For industrial process monitoring, Kunze and Fay~\cite{Kunze2024ACDG} proposed an adaptive causal directed graph that integrates real-time actuator information to capture changes in causal dependencies during alarm-flood situations. Christopher and Grastien~\cite{christopher2024critical} studied the observation requirements for fault diagnosis and characterized the minimum amount of system information needed to distinguish between fault conditions.

Other approaches formulate diagnosis as a reachability problem. Gao et al.~\cite{Gao2023} used zone automata for timed discrete-event system diagnosis, whereas El Bouzaidi et al.~\cite{ElBouzaidiTiali2025} combined timed automata and dioid algebra for cyber-attack detection. Alternative paradigms include Petri-net residuals for CPS diagnosis~\cite{Basile2022} and stochastic Petri-net-based process mining as an interpretable diagnostic benchmark~\cite{Vitale2026}. Thus, a variety of diagnosis methods is available.

\begin{figure*}[t]
    \centering
    \includegraphics[width=1\linewidth]{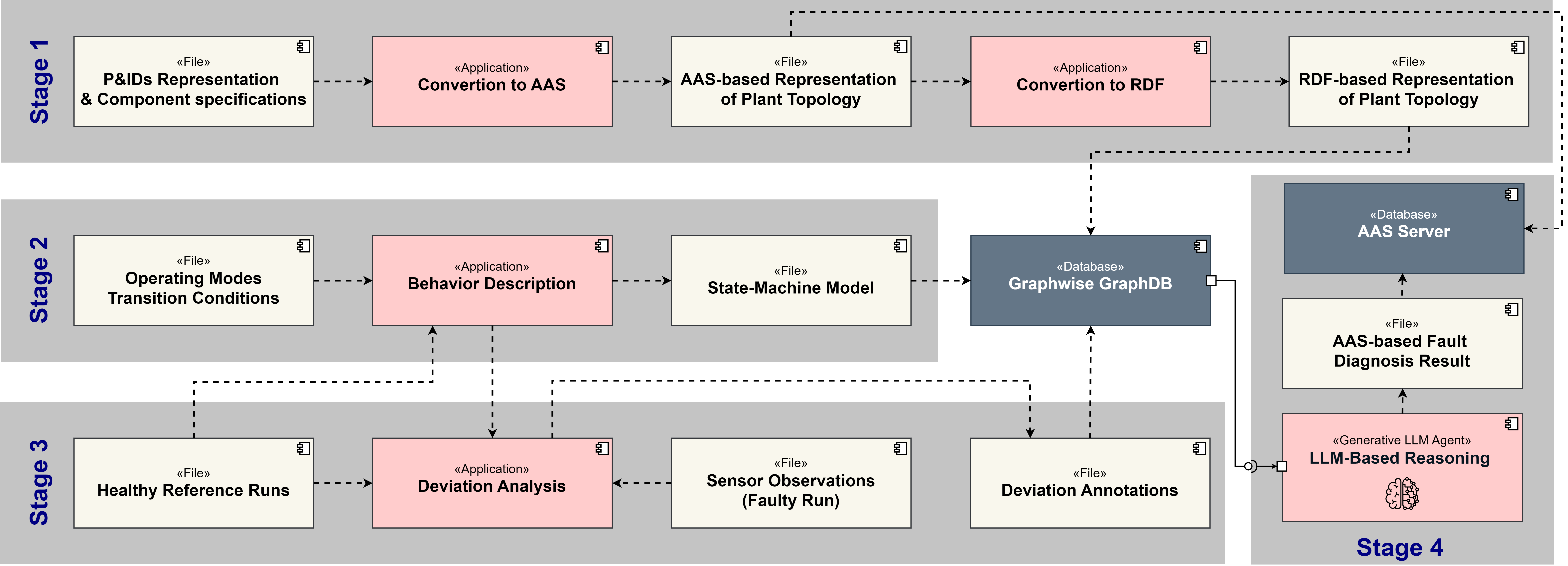}
    \caption{The Overview of the four-stage AAS-based diagnostic approach}
    \label{Approach}
\end{figure*}


\subsection{Automatic Generation of AAS Data}
Existing approaches to automated AAS generation can be broadly classified into rule-based and LLM-based methods~\cite{xia2024generation}. LLM-based approaches leverage the semantic understanding and contextual interpretation capabilities of LLMs to identify relevant information, establish correspondences between heterogeneous data representations, and generate AAS models with less reliance on manually specified mappings. The use of standardized identifiers and semantic descriptions can further facilitate the interpretation and assignment of engineering information to appropriate AAS elements and submodels~\cite{xia2024generation,kohle2026tool,haller2026llm,AhvanoueeJESIE2}. Nevertheless, ensuring the structural validity and semantic consistency of the generated AAS models remains an important challenge.

In contrast, rule-based approaches transform heterogeneous data sources into AAS models using predefined schema mappings, transformation rules, and structural correspondences between source data and the target AAS metamodel. These approaches provides deterministic and compliant transformations with predefined structural requirements. However, their applicability is constrained by the effort required to define, adapt, and maintain the mappings. This limitation becomes particularly relevant when source data originate from different engineering tools, exhibit heterogeneous data structures, or employ inconsistent naming conventions~\cite{dorn2026intent,miny2020model,da2023toward,schmidt2023increasing}.

Despite recent advances in automated AAS generation~\cite{dorn2026intent,miny2020model,da2023toward,schmidt2023increasing,xia2024generation,kohle2026tool,haller2026llm,AhvanoueeJESIE2}, the representation and management of fault diagnosis results within the AAS ecosystem, however, remain insufficiently investigated. In particular, integrating diagnostic information into existing asset representations requires addressing not only the structural organization of AAS submodels but also the interoperability and consistent management of diagnostic results alongside the associated engineering information.

\section{The Proposed Approach}\label{sec:approach}

This paper proposes an LLM-based approach for diagnosing CPSs comprising four stages. First, system components and their interactions are represented using interoperable AAS submodels, which are subsequently transformed into the KG format. Second, expected system behavior is formally modeled as a state machine. Third, deviation analysis semantically characterizes discrepancies between expected and observed behavior. Finally, an LLM analyzes these deviations and system information to identify potential root causes and recommend corrective actions. Diagnostic results are represented automatically in AAS format for interoperable, machine-readable exchange of diagnostic knowledge. Fig.~\ref{Approach} illustrates the overall diagnostic pipeline. Section~\ref{subsec:information_model} describes how the system topology, component relationships, and associated information are transformed into a KG-based representation in Stage~1. In Stage~2, this representation is extended with the behavioral model of the plant, thereby integrating the expected system behavior into the KG-based plant representation, as described in Section~\ref{subsec:DeviationAnalysis}. Section~\ref{subsec:llm-diagnosis} covers Stage~3 and the diagnostic reasoning of Stage~4. Here, the observed system behavior is compared with the expected behavior, and the identified discrepancies are characterized and annotated with severity scores. An LLM then retrieves relevant system knowledge from the KG through an MCP server and analyzes it together with these deviations to infer potential root causes and recommend corrective actions. Section~\ref{subsec:AAS-diagnosis} completes Stage~4 by transforming the resulting diagnostic report into an interoperable AAS-based representation.

\begin{figure*}[t]
    \centering
    \includegraphics[width=0.95\linewidth]{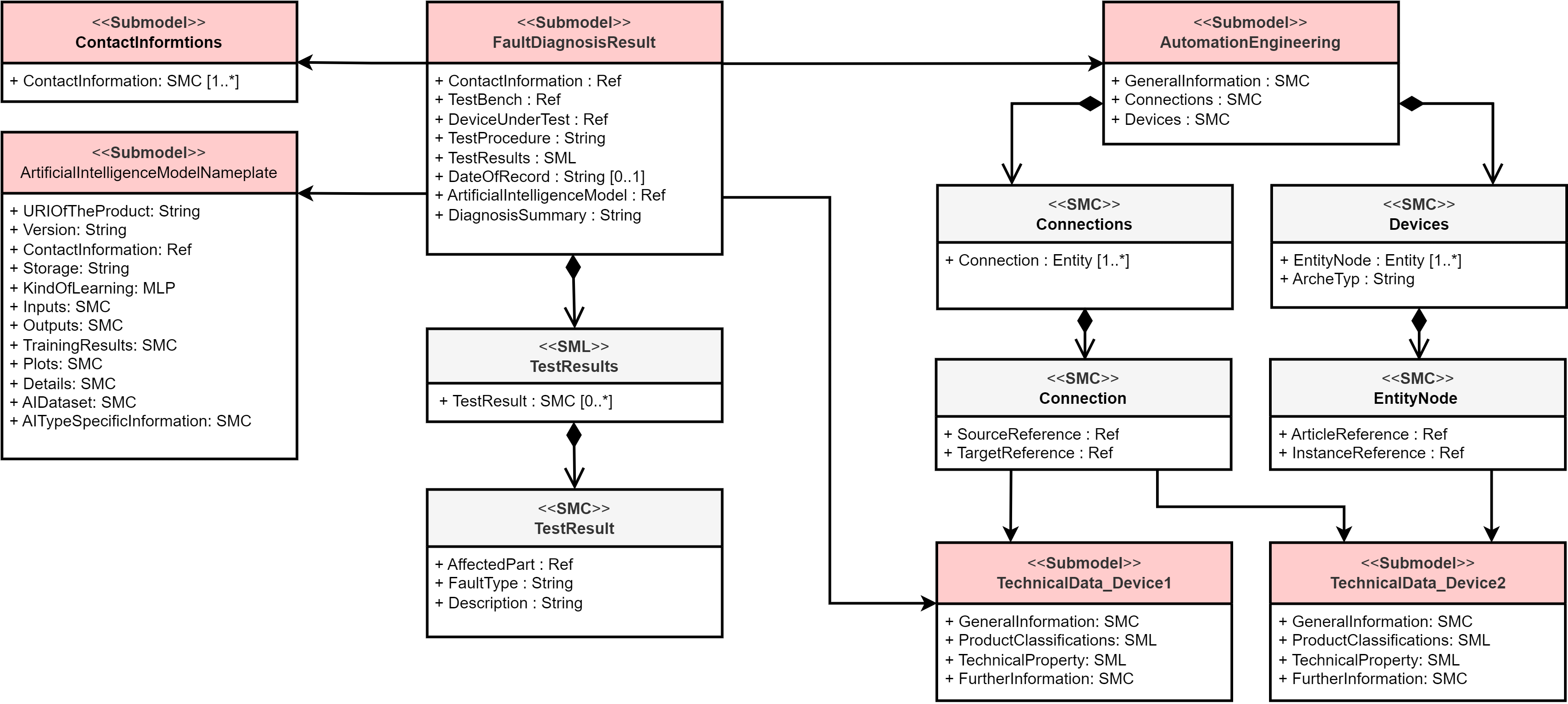}
    \caption{The proposed structure of \emph{FaultDiagnosisResult} submodel}
    \label{UML}
\end{figure*}


\subsection{Stage 1: Information Model} \label{subsec:information_model}
Industrial engineering data originate from heterogeneous sources and are commonly stored in different formats. In this work, engineering information from the AML plant model is automatically transformed into AAS format using a Python-based script that implements predefined mapping rules. This automated rule-based approach relies on mappings defined and implemented in advance, without involving LLMs in the transformation process, ensuring standardized and semantically consistent representations of the source data. The transformation involves analyzing the source schema to identify and extract relevant entities, attributes, and relationships. These elements are then mapped to the corresponding concepts of the AAS metamodel, including \emph{Submodels}, \emph{SubmodelElements}, and \emph{ConceptDescriptions}. In addition, identifiers and units are normalized to maintain syntactic consistency and semantic alignment across assets. The resulting AAS representation captures the plant structure, including the overall P\&ID, project hierarchy, and physical connections between components. This information is represented in the standardized \emph{AutomationEngineering}~\cite{AutomationEngineering} submodel, whereas individual components and their technical specifications, such as tanks, valves, pumps, and pipes, are described using the standardized \emph{TechnicalData} submodel~\cite{TechnicalData}, as illustrated in Fig.~\ref{UML}. Subsequently, the \emph{py-aas-rdf}\footnote{\url{https://github.com/mhrimaz/py-aas-rdf}} library is used to convert the resulting AAS instances into KG representations. 

The structural representation is complemented by the SOSA/SSN ontology~\cite{Janowicz2019}, which describes the measurement and actuation infrastructure of the plant. Each sensor is linked to the \emph{sosa:ObservableProperty} it measures and each actuator to the \emph{sosa:ActuatableProperty} it affects, and these properties are assigned to the corresponding components via \emph{ssn:isPropertyOf}. Since sensors, actuators, and components already exist in the AAS, only these links are added. In plants whose AAS includes the \emph{AssetInterfacesDescription}~\cite{IDTA02017} and \emph{AssetInterfacesMappingConfiguration}~\cite{IDTA02027} submodels, the assignment of recorded signals to sensors can be taken directly from the AAS. 

In addition to establishing these static correspondences, the temporal evolution of sensor and actuator values within each discrete state of the timed automaton must be formally represented. To this end, the time-dependent behavior of measurement and actuation signals is represented using the OpenMath ontology~\cite{openmath_rdf}, which provides machine-readable mathematical expressions and formal semantics through Content Dictionaries. This representation covers constants, linear, piecewise-defined, and transcendental functions, associating them with the corresponding property states. Thus, signal evolution can be described over the entire state residence time rather than only at state entry or exit.

\subsection{Stage 2: Deviation Analysis} \label{subsec:DeviationAnalysis}
The deviation analysis is adopted from~\cite{Kunze2026IECON}. For each signal, the residual between the faulty recording and the mean of several fault-free runs is normalized to the healthy signal range and segmented according to the states of the learned timed automaton. Within each state, a rule-based classifier assigns qualitative deviation patterns, such as offset, drift, or dropout, together with a severity score.

Each finding is represented as a \emph{sosa:Observation} that is \emph{sosa:madeBySensor} the corresponding sensor, holds the deviation pattern and severity as \emph{sosa:hasResult}, and is linked to its automaton state via \emph{ta:correspondsToState}. The observations of a run are attached to a run node with a randomized identifier. From this node, each deviation can be traced to the affected component, its position in the plant topology, and the actuation context of the state.

\subsection{Stage 3: LLM-based Diagnosis} \label{subsec:llm-diagnosis}
The diagnostic reasoning is adopted from~\cite{Kunze2026IECON}. An LLM accesses the KG through an MCP server connected to the SPARQL endpoint and retrieves information on demand, so the graph is never placed in the prompt and no plant-specific training is required. Each session starts from the IRI of an anonymized run node. From there, the LLM traces the observations through the sensors and automaton states to the affected components. It then ranks root-cause hypotheses by checking whether the observed deviations are consistent with the propagation paths in the plant topology. A pump leakage, for instance, should cause correlated deviations downstream of the pump, whereas a sensor fault affects only the reading of that sensor. The resulting textual diagnostic report contains the ranked hypotheses, their explanations, and forms the input for Stage 4.


\begin{table*}[t]
\centering
\caption{Structure of the \emph{FaultDiagnosisResult} submodel}
\label{tab:fault_diagnosis_result}
\renewcommand{\arraystretch}{1.2}

\begin{tabularx}{\textwidth}{
>{\raggedright\arraybackslash}p{3.5cm}
>{\raggedright\arraybackslash}p{1cm}
>{\raggedright\arraybackslash}X
>{\centering\arraybackslash}p{1.2cm}
}
\toprule
\textbf{Submodel Element} &
\textbf{Type} &
\textbf{Description} &
\textbf{Cardinality} \\
\midrule

\lvlA\ \emph{ContactInformation} & Ref & References the contact information associated with the fault diagnosis result. & 1 \\
\lvlA\ \emph{TestBench} & Ref & References the test bench on which the diagnostic test was performed. & 1 \\
\lvlA\ \emph{DeviceUnderTest} & Ref & References the Device Under Test (DUT) for which the fault diagnosis was performed. & 1 \\
\lvlA\ \emph{TestProcedure} & Prop & Identifies the test procedure used to perform the diagnostic test. & 1 \\
\lvlA\ \emph{TestResults} & SML & Lists the results obtained from the diagnostic test procedure. & 1 \\
\lvlA\ \emph{DateOfRecord} & Prop & Specifies the date on which the fault diagnosis result was recorded. & 0..1 \\
\lvlA\ \emph{ArtificialIntelligenceModel} & Ref & References the artificial intelligence model used to generate or support the fault diagnosis. & 1 \\
\lvlA\ \emph{DiagnosisSummary} & Prop & Summarizes the result of diagnosis process. & 1 \\

\bottomrule
\end{tabularx}
\end{table*}


\subsection{Stage 4: AAS-based Representation of Diagnosis Result} \label{subsec:AAS-diagnosis}

To ensure the interoperability, traceability, and systematic reuse of diagnostic outcomes, a dedicated \emph{FaultDiagnosisResult} AAS submodel is developed to provide a standardized digital representation of the fault diagnosis process and its results. Beyond capturing the identified fault, the submodel records essential contextual and provenance information, including the diagnosis date, the LLM model employed, the device under test (DUT), the associated test bench, and the person responsible for performing the diagnosis. By linking the diagnostic outcome to the relevant assets, test infrastructure, and responsible personnel, the submodel establishes a structured digital record of the diagnosis and its execution context. This representation supports traceability and facilitates the integration of diagnostic results into broader engineering workflows. The developed \emph{FaultDiagnosisResult} submodel and its constituent elements are summarized in Table~\ref{tab:fault_diagnosis_result}, while the relationships between the submodels are illustrated in Fig.~\ref{UML}.

To populate the proposed submodel automatically, an LLM-based method is developed to transform textual fault diagnosis reports into AAS-compliant instances. The textual reports represent the output of the diagnostic process and contain the identified fault hypotheses, their explanations, and recommended corrective actions. The proposed method processes these reports and extracts the relevant diagnostic information, interpreting it in the context of the predefined \emph{FaultDiagnosisResult} structure. In particular, the extracted information is mapped to the corresponding \emph{SubmodelElements}, while references to the associated assets, test infrastructure, contact information, and LLM model are incorporated into the resulting AAS representation. The extracted diagnostic findings are mapped to the \emph{TestResults} element, while an overall interpretation of the diagnosis is captured in \emph{DiagnosisSummary}. Defined as a \emph{SubmodelElementList (SML)}, \emph{TestResults} contains individual fault hypotheses, ordered by their priority as assessed by the LLM. Each hypothesis comprises an \emph{AffectedPart} element referencing the affected component, a \emph{FaultType} element specifying the type of fault, and a \emph{Description} element providing a textual explanation of the identified fault. The resulting information is then structured according to the AAS metamodel and serialized as an AAS instance. This transformation converts the original human-readable diagnostic report into a standardized, machine-readable representation that can be integrated into existing AAS environments. Consequently, diagnostic results become directly associated with the relevant assets and can be accessed and reused by other Industry 4.0 applications.

\section{Industrial Use Case}\label{sec:usecase}
This section presents the industrial use case used to assess its applicability. The industrial use case is the aircraft main-engine fuel system adapted from~\cite{Janzen2025AvionicFuelPump}, on which the diagnostic approach was previously evaluated in~\cite{Kunze2026IECON}. As a safety-critical subsystem, the fuel system supplies precisely metered fuel to the combustion chamber. Its main components include a pressurized boost-stage tank, a fixed-displacement gear pump, a bypass valve, a pressure relief valve (PRV), a fuel metering unit (FMU), and injector nozzles. Among the nine single-component fault scenarios defined for this system, eight (f1--f8) are considered in this work. These comprise motor-drive noise, dropouts of the FMU pressure sensor and the engine flow sensor, internal pump leakage, a change in volumetric displacement, PRV leakage, and mispositioning of the metering orifices in the FMU and the bypass valve.

Rather than conducting new diagnostic experiments, the evaluation builds on the results of~\cite{Kunze2026IECON}, where  each of the eight fault scenarios was simulated in five independent runs and each run was diagnosed in an isolated session by Gemini-2.5-Pro, using only the deviation annotations and the plant model associated with that run. The resulting 40 textual diagnostic reports for faults f1 to f8 serve as input for the generation of \emph{FaultDiagnosisResult} submodels described in Section~\ref{subsec:AAS-diagnosis}. The evaluation therefore concerns the transformation of diagnostic reports into AAS-based semantic, whereas the diagnostic accuracy of the underlying approach is reported in~\cite{Kunze2026IECON}. The complete dataset and the diagnostic reports in PDF format are publicly available\footnote{\url{https://github.com/HRAhvanouee/AAS4FaultDiagnosis}}.

\section{Evaluation}\label{sec:evaluation}
This section evaluates the integration of fault diagnosis results with the AAS, with a particular focus on Stage 4 of the proposed architecture. This stage focuses on transforming textual fault diagnosis reports into semantically defined, AAS-compliant \emph{FaultDiagnosisResult} submodels using LLMs. The evaluation investigates the ability of different LLMs to extract and structure diagnostic information from textual reports and represent it according to the predefined AAS submodel structure. To this end, the generated AAS instances are compared against expert-validated ground-truth models, and their generation quality and reliability are assessed using defined evaluation metrics.

\subsection{Comparative Evaluation of LLM-Based AAS Generation} \label{subsec:comparative_evaluation}
To establish a reference for evaluating the generated AAS instances, expert-validated ground-truth \emph{FaultDiagnosisResult} submodels were created for all 40 fault diagnosis reports. For each report, the corresponding submodel was manually constructed by domain experts according to predefined modeling rules and subsequently verified by other experts in terms of syntactic correctness, semantic consistency, correct identification of the affected asset, and accurate mapping of fault causes and their associated priorities to the corresponding AAS elements. The ground truth reflects the diagnostic information documented in each report, rather than the actual fault simulated. Consequently, the evaluation concerns the faithful representation of the reported diagnosis in the generated AAS submodel, irrespective of the correctness of the diagnosis itself. The outputs generated by the LLM models were then compared against these reference models. The comparison considers both semantically relevant discrepancies and non-semantic serialization differences. Deviations affecting engineering semantics, attribute values, object relationships, or references were classified as errors. In contrast, differences attributable solely to serialization artifacts (e.g., formatting, whitespace, or element ordering) or automatically generated identifiers were not considered failures, provided that they did not alter the model semantics.

The experimental evaluation comprises 120 generation attempts (3 LLM Models × 40 fault diagnosis results in textual format). The evaluated models were \emph{Mistral 4}, \emph{Qwen 3}, and \emph{GPT-OSS}, with their exact model identifiers provided in Table~\ref{tab:model_comparison}. Each report was processed once by each model, ensuring that all three models were evaluated on the same set of input instances and against the corresponding expert-validated reference submodels. To the best of our knowledge, no alternative method for the automatic generation of \emph{FaultDiagnosisResult} submodels is currently available; therefore, the three LLMs are evaluated comparatively, without a conventional baseline method. To reduce variability arising from stochastic decoding, the temperature parameter of all LLMs was fixed to zero. Prompt development was conducted using dedicated development scenarios and completed before the evaluation phase. Once finalized, the prompts were frozen and remained unchanged throughout the evaluation.

\subsection{Evaluation Metrics and Criteria} \label{subsec:evaluation_metric}

The evaluation considers two main criteria. The integrity of the generated AAS is assessed by ensuring that the existing plant representation is preserved in its entirety and that the integration of diagnostic information does not alter any previously modeled asset information. Furthermore, the content of the generated \emph{FaultDiagnosisResult} submodel is evaluated through an element-wise comparison with the expert-validated ground truth. Semantically relevant discrepancies in engineering semantics, attribute values, object relationships, and references are considered errors, whereas non-semantic serialization differences, such as formatting, whitespace, element ordering, and automatically generated identifiers, are disregarded provided that they do not affect model semantics. To evaluate the end-to-end performance of the proposed framework, the \emph{Effective Generation Rate} (EGR) is introduced as a ground-truth-based metric that quantifies the percentage of generated outputs matching the expert-validated reference results without requiring manual intervention, as defined in~(\ref{eq:EGR}). EGR is calculated as

\begin{equation}
\mathrm{EGR} =
\frac{N_{\text{successful}}}{N_{\text{total}}}
\times 100
\label{eq:EGR}
\end{equation}

where $N_{\text{successful}}$ denotes the number of successfully generated \emph{SubmodelElements} and $N_{\text{total}}$ represents the total number of generated \emph{SubmodelElements}. In addition to EGR for a more fine-grained assessment, the generation outcomes are classified into four categories: \emph{Correct}, \emph{Incorrect}, \emph{Error}, and \emph{Generation Failed}. An element is classified as \emph{Correct} if its value matches the corresponding ground-truth element, and as \emph{Incorrect} if it exists but exhibits a content discrepancy. The \emph{Error} category comprises both missing elements, i.e., elements expected according to the ground truth but absent from the generated submodel, and additional elements, i.e., elements present in the generated submodel but not specified in the ground truth. Finally, \emph{Generation Failed} refers to attempts in which no submodel is successfully generated, including cases resulting from technical or processing errors. These criteria are applied consistently across all three LLMs and fault diagnosis reports to enable a comparative assessment of their generation quality and reliability.

\begin{table}[t]
\centering
\footnotesize
\caption{Generation Outcomes of the Evaluated LLMs for AAS-based Fault Diagnosis Results}
\label{tab:model_comparison}
\begin{tabular}{@{}l c c c c@{}}
\toprule
\textbf{LLM (model ID)} & \textbf{Correct (EGR)} & \textbf{Incorrect} & \textbf{Missing} & \textbf{Generation failed} \\
\midrule
\begin{tabular}[t]{@{}l@{}}Mistral 4\\ \texttt{\scriptsize mistralai-mistral-small-4-119b-2603}\end{tabular}
& 624 (82.1\%) & 117 (15.4\%) & 0 (0.0\%) & 19 (2.5\%) \\ \addlinespace
\begin{tabular}[t]{@{}l@{}}Qwen 3\\ \texttt{\scriptsize qwen-qwen3-8-27b}\end{tabular}
& 732 (96.3\%) & 28 (3.7\%) & 0 (0.0\%) & 0 (0.0\%) \\ \addlinespace
\begin{tabular}[t]{@{}l@{}}GPT OSS\\ \texttt{\scriptsize openai-gpt-oss-120b}\end{tabular}
& 363 (47.8\%) & 354 (46.6\%) & 24 (3.2\%) & 19 (2.5\%) \\
\bottomrule
\end{tabular}
\end{table}

\subsection{ Evaluation Results} \label{subsec:evaluation_Results}

Table~\ref{tab:model_comparison} summarizes the generation outcomes of the three evaluated LLMs across 40 fault diagnosis reports, comprising 760 reference elements per model. \emph{Qwen 3} achieves the highest EGR, with 732 correctly generated elements (96.3\%) and 28 incorrect elements (3.7\%), with no missing elements or generation failures. \emph{Mistral 4} achieves an EGR of 82.1\%, with 624 correct (82.1\%) and 117 incorrect elements (15.4\%). Additionally, 19 elements (2.5\%) are associated with failed generation attempts. \emph{GPT OSS} exhibits the lowest EGR of 47.8\%, with 363 correct (47.8\%) and 354 incorrect elements (46.6\%). Furthermore, 24 elements (3.2\%) are missing, while 19 elements (2.5\%) are associated with failed generation attempts. Overall, \emph{Qwen 3} demonstrates the highest reliability in extracting and representing diagnostic information within the AAS, followed by \emph{Mistral 4}. In contrast, the substantially lower EGR of \emph{GPT OSS} indicates considerable limitations in generating accurate \emph{FaultDiagnosisResult} submodels. A substantial proportion of generated elements by \emph{GPT OSS} exhibited discrepancies with the expert-validated ground truth, indicating a tendency to generate hallucinated or unsupported diagnostic information. This may reflect limitations in grounding generated content in the source reports and maintaining semantic consistency with the predefined AAS submodel structure.

\section{Conclusion}\label{sec:conclusion}

This paper presented an LLM-driven approach for interoperable fault diagnosis in Industry 4.0 environments using the AAS. The proposed approach integrates AAS-based plant structure into a KG, enabling an LLM to retrieve relevant engineering information and generate ranked fault hypotheses. Furthermore, a dedicated \emph{FaultDiagnosisResult} submodel as semantic for the results of fault diagnosis process was introduced to represent diagnostic findings, explanations, and recommended corrective actions in a standardized, machine-readable format. By transforming textual diagnostic reports into AAS-compliant instances, the approach provides diagnostic results to be associated with the corresponding assets and integrated into existing engineering environments.

The evaluation investigated the automatic generation of AAS-based fault diagnosis results using three LLMs across the experimental configurations. The results demonstrate the potential of LLMs to transform unstructured diagnostic information into structured AAS representations. However, the remaining \emph{Fail} and \emph{Missing} cases indicate that reliable generation of semantically correct submodels cannot yet be assumed and that further validation is necessary. 

Future work will focus on improving the semantic accuracy and reliability of generated submodels, extending the evaluation to additional industrial systems and diagnostic scenarios, and investigating automated validation mechanisms for generated AAS instances. Further evaluation using real-world industrial data will also be necessary to assess the applicability and scalability of the proposed approach. Ultimately, this work contributes toward integrating LLM-driven fault diagnosis into interoperable asset information infrastructures.

\section*{Acknowledgment}
This research article is funded by dtec.bw – Digitalization and Technology Research Center of the Bundeswehr as part of the project \textit{ProMoDi}. dtec.bw is funded by the European Union – NextGenerationEU.

\bibliographystyle{IEEEtran}
\bibliography{references}

@inproceedings{dorn2026intent,
  title={{Intent Semantics: Explicit Verification Status demonstrated on the Asset Administration Shell}},
  author={Dorn, Moritz and Auer, Marcel and Barth, Mike},
  booktitle={31st IEEE International Conference on Emerging Technologies and Factory Automation (ETFA 2026)},
  year={2026}
}

@article{xia2024generation,
  title={{Generation of Asset Administration Shell with Large Language Model Agents: Toward Semantic Interoperability in Digital Twins in the Context of Industry 4.0}},
  author={Xia, Yuchen and Xiao, Zhewen and Jazdi, Nasser and Weyrich, Michael},
  journal={IEEE Access},
  volume={12},
  pages={84863--84877},
  year={2024},
  publisher={IEEE}
}

@inproceedings{kohle2026tool,
  title={{Tool-based agentic AI for Asset Administration Shell Generation}},
  author={K{\"o}hle, Kay and Anicic, Darko and Runkler, Thomas A},
  booktitle={2026 IEEE 9th International Conference on Industrial Cyber-Physical Systems (ICPS)},
  year={2026},
  organization={IEEE}
}

@article{haller2026llm,
  title={{LLM-Based Modelling of AAS-Compliant Digital Twins to Describe Capabilities in Manufacturing-as-a-Service}},
  author={Haller, Marc Leon and Watson, Kym and Sch{\"o}ppenthau, Felix and Stojanovic, Ljiljana},
  journal={Applied Sciences},
  volume={16},
  number={10},
  pages={5059},
  year={2026},
  publisher={MDPI}
}

@inproceedings{miny2020model,
  title={{Model Transformation for Asset Administration Shells}},
  author={Miny, Torben and Thies, Michael and Epple, Ulrich and Diedrich, Christian},
  booktitle={IECON 2020 The 46th Annual Conference of the IEEE Industrial Electronics Society},
  year={2020},
  organization={IEEE}
}

@inproceedings{da2023toward,
  title={{Toward a Mapping of Capability and Skill Models using Asset Administration Shells and Ontologies}},
  author={Da Silva, Luis Miguel Vieira and K{\"o}cher, Aljosha and Gill, Milapji Singh and Weiss, Marco and Fay, Alexander},
  booktitle={2023 IEEE 28th International Conference on Emerging Technologies and Factory Automation (ETFA)},
  year={2023},
  organization={IEEE}
}

@article{schmidt2023increasing,
  title={{Increasing Interoperability Between Digital Twin Standards and Specifications: Transformation of DTDL to AAS}},
  author={Schmidt, Carlos and Volz, Friedrich and Stojanovic, Ljiljana and Sutschet, Gerhard},
  journal={Sensors},
  volume={23},
  number={18},
  pages={7742},
  year={2023},
  publisher={MDPI}
}

@article{TechnicalData,
  title        = {{Generic Frame for Technical Data for Industrial Equipment in Manufacturing}},
  author       = {{IDTA}},
  number       = {02003},
  year         = {2025},
  url          = {https://industrialdigitaltwin.org/wp-content/uploads/2025/03/IDTA-02003\_Generic-Frame-for-Technical-Data.pdf}
}

@article{AutomationEngineering,
  title={{Automation Engineering}},
  author={IDTA},
  number={02037},
  year={2025}
}

@article{AhvanoueeJESIE2,
  title={{Agentic Large Language Models for Integrating Engineering Changes in Industry 4.0 Toolchains}},
  author={Ahvanouee, Hesam Rezaee and Zhang, Jingxi and Auer, Marcel and Manca, Gianluca and Wortmann, Andreas and Barth, Mike and Fay, Alexander},
  journal={IEEE Journal of Emerging and Selected Topics in Industrial Electronics},
  year={2026},
  publisher={IEEE}
}

@article{AhvanoueeJESIE,
  title={{AAS-based Interoperable and Collaborative Toolchain Framework for Automation Engineering}},
  author={Ahvanouee, Hesam Rezaee and Auer, Marcel and Barth, Mike and Fay, Alexander},
  journal={IEEE Journal of Emerging and Selected Topics in Industrial Electronics},
  year={2026},
  publisher={IEEE},
  doi={10.1109/JESTIE.2026.3709130}
}

@inproceedings{ahvanouee2025,
  title={{Towards a Standardized and Dynamic Toolchain in Automation Engineering}},
  author={Ahvanouee, Hesam Rezaee and Fay, Alexander},
  booktitle={2025 IEEE 4th Industrial Electronics Society Annual On-Line Conference (ONCON)},
  pages={1--6},
  year={2025},
  organization={IEEE},
  doi = {10.1109/ONCON68412.2025.11383889}
}

@inproceedings{ahvanouee2025asset,
  title={{Asset administration shells for integrated toolchains and collaborative automation engineering: Insights from the Factory-X project}},
  author={Ahvanouee, Hesam Rezaee and Hoos, Johannes and Sautter, Bj{\"o}rn and Kiele-Dunsche, Markus and Arnold, Dieter and Heidrich, Konrad and Bleibdrey, Jonas and Schmelter, Josef and Haag, Heiko and Fay, Alexander},
  booktitle={2025 IEEE 8th International Conference on Industrial Cyber-Physical Systems (ICPS)},
  pages={1--6},
  year={2025},
  organization={IEEE},
  doi = {10.1109/ICPS65515.2025.11087834}
}

@inproceedings{schaper2025automatic,
  title={{Automatic Behavior Simulation Model Generation for Virtual Commissioning of Machine Tools Through Engineering Data Integration}},
  author={Schaper, Sascha and Listl, Franz Georg and Schenk, Tim and Grimm, Stephan and Ast, Alexandra and Verl, Alexander},
  booktitle={2025 IEEE 30th International Conference on Emerging Technologies and Factory Automation (ETFA)},
  pages={1--8},
  year={2025},
  organization={IEEE},
  doi = {10.1109/ETFA65518.2025.11205741}
}

@inproceedings{ahvanouee2026generative,
  title={{Generative AI-Driven Analysis within the AAS-based Data Ecosystem}},
  author={Rezaee Ahvanouee, Hesam and Rimaz, Mohammad Hossein and Namaki Araghi, Sina and Fay, Alexander},
  booktitle={IECON 2026--52nd Annual Conference of the IEEE Industrial Electronics Society},
  year={2026, In Press},
  organization={IEEE}
}

@inproceedings{Kunze2026IECON,
  title={{Zero-Shot Fault Diagnosis of an Aircraft Fuel System via Model Context Protocol-Based Knowledge Graph Querying and LLMs}},
  author={Kunze, Franz C. and Janzen, Felix L. and Singh, Manjinder and Westermann, Tom and Diedrich, Alexander and Manca, Gianluca and Gehlhoff, Felix and Niggemann, Oliver and Fay, Alexander},
  booktitle={IECON 2026--52nd Annual Conference of the IEEE Industrial Electronics Society},
  year={2026, In Press},
  organization={IEEE}
}

@article{industrial2023specificationP1,
  title={{Specification of the Asset Administration Shell—Part 1: Metamodel}},
  author={IDTA},
  number={01001--3},
  year={2023},
  url= {https://industrialdigitaltwin.org/wp-content/uploads/2023/06/IDTA-01001-3-0_SpecificationAssetAdministrationShell_Part1_Metamodel.pdf}
}

@article{Herwig2025,
  author  = {Herwig, N. and Borghesani, P. and Smith, W. and Peng, Z.},
  title   = {{Signal Processing- and Physics-Informed Neural Network for Explainable Bearing Condition Monitoring}},
  journal = {Mech. Syst. Signal Process.},
  volume  = {235},
  pages   = {112925},
  year    = {2025}
}

@article{Rajaoarisoa2025,
  author  = {Rajaoarisoa, Lala and Randrianandraina, Raubertin and Nalepa, Grzegorz J. and Gama, Jo\~{a}o},
  title   = {{Decision-Making Systems Improvement Based on Explainable Artificial Intelligence Approaches for Predictive Maintenance}},
  journal = {Eng. Appl. Artif. Intell.},
  volume  = {139},
    number = {109601},
  year    = {2025}
}

@article{ElBouzaidiTiali2025,
  author  = {El Bouzaidi Tiali, Bouthayna and Amari, Said},
  title   = {Modeling and Modular Detection of Time Attacks in Cyber--Physical Systems Based on Timed Automata with Guards and Dioid Algebra},
  journal = {Comput. Secur.},
  volume  = {157},
  pages   = {104535},
  year    = {2025}
}

@article{Gao2023,
  author  = {Gao, C. and Lefebvre, D. and Seatzu, C. and Li, Z. and Giua, A.},
  title   = {Fault Diagnosis of Timed Discrete Event Systems},
  journal = {IFAC-PapersOnLine},
  volume  = {56},
  number  = {2},
  pages   = {9612--9617},
  year    = {2023}
}

@article{Ji2023,
  author  = {Ji, Ziwei and Lee, Nayeon and Frieske, Rita and Yu, Tiezheng and Su, Dan and Xu, Yan and Ishii, Etsuko and Bang, Ye Jin and Madotto, Andrea and Fung, Pascale},
  title   = {Survey of Hallucination in Natural Language Generation},
  journal = {ACM Comput. Surv.},
  volume  = {55},
  number  = {12},
  pages   = {248:1--248:38},
  year    = {2023}
}

@inproceedings{Li2023,
  author    = {Li, Junyi and Cheng, Xiaoxue and Zhao, Wayne Xin and Nie, Jian-Yun and Wen, Ji-Rong},
  title     = {{HaluEval}: A Large-Scale Hallucination Evaluation Benchmark for Large Language Models},
  booktitle = {Proc. Conf. Empirical Methods Natural Lang. Process.},
  pages     = {6449--6464},
  year      = {2023}
}

@inproceedings{Jin2024,
  author    = {Jin, Ming and Zhang, Yifan and Chen, Wei and Zhang, Kexin and Liang, Yuxuan and Yang, Bin and Wang, Jindong and Pan, Shirui and Wen, Qingsong},
  title     = {Position: What Can Large Language Models Tell Us about Time Series Analysis},
  booktitle = {Proc. Int. Conf. Mach. Learn.},
  volume    = {235},
  pages     = {22260--22276},
  year      = {2024}
}

@article{Goncalves.2019,
  author  = {Gon{\c{c}}alves, Eder Mateus Nunes and Freitas, Alvaro and Botelho, Silvia},
  title   = {An {AutomationML} Based Ontology for Sensor Fusion in Industrial Plants},
  journal = {Sensors},
  volume  = {19},
  number  = {6},
  pages   = {1311},
  year    = {2019},
  doi     = {10.3390/s19061311}
}

@ARTICLE{Westermann2025,
  author={Westermann, Tom and Ramonat, Malte and Hujer, Johannes and Gehlhoff, Felix and Fay, Alexander},
  journal={IEEE Open J. Ind. Electron. Soc.}, 
  title={{Automatic Mapping of AutomationML Files to Ontologies for Graph Queries and Validation}}, 
  year={2026},
  volume={7},
  number={},
  pages={589-607},
  }

@article{chi2022knowledge,
  title={Knowledge-based fault diagnosis in industrial internet of things: a survey},
  author={Chi, Yuanfang and Dong, Yanjie and Wang, Z Jane and Yu, F Richard and Leung, Victor CM},
  journal={IEEE Internet of Things Journal},
  volume={9},
  number={15},
  pages={12886--12900},
  year={2022},
  publisher={IEEE}
}

@article{christopher2024critical,
  author  = {Christopher, Cody James and Grastien, Alban},
  title   = {Critical Observations in Model-Based Diagnosis},
  journal = {Artif. Intell.},
  volume  = {331},
  pages   = {104116},
  year    = {2024}
}

@inproceedings{maier2014online,
  author    = {Maier, Alexander},
  title     = {Online Passive Learning of Timed Automata for Cyber-Physical Production Systems},
  booktitle = {2014 IEEE 12th Int. Conf. Ind. Inform.},
  pages     = {60--66},
  year      = {2014}
}

@article{Vitale2026,
  author  = {Vitale, Francesco and Dall'Ora, Nicola and Gaiardelli, Sebastiano and Fraccaroli, Enrico and Mazzocca, Nicola and Fummi, Franco},
  title   = {Process Mining-Driven Modeling and Simulation to Enhance Fault Diagnosis in Cyber--Physical Systems},
  journal = {J. Manuf. Syst.},
  volume  = {84},
  pages   = {189--206},
  year    = {2026}
}

@article{Basile2022,
  author  = {Basile, Francesco and Ferrara, Luigi},
  title   = {Residuals-Based Fault Diagnosis of Industrial Automation Systems Using Timed and Untimed Interpreted Petri Nets},
  journal = {Control Eng. Pract.},
  volume  = {129},
  pages   = {105361},
  year    = {2022}
}

@inproceedings{Janzen2025AvionicFuelPump,
  author    = {Janzen, Felix Leonhard and Moddemann, Lukas and Diedrich, Alexander and Niggemann, Oliver},
  title     = {Avionic Main Fuel Pump Simulation and Fault-Diagnosis Benchmark},
  booktitle = {},
  publisher = {arXiv},
  year      = {2026},
  note = {\href{https://doi.org/10.48550/ARXIV.2604.22869}{doi: 10.48550/ARXIV.2604.22869}}
}

@inproceedings{merkelbach2024u,
  author    = {Merkelbach, Silke and Diedrich, Alexander and Sztyber-Betley, Anna and Trav{\'e}-Massuy{\`e}s, Louise and Chanthery, Elodie and Niggemann, Oliver and Dumitrescu, Roman},
  title     = {Using Multi-Modal {LLMs} to Create Models for Fault Diagnosis},
  booktitle = {Int. Conf. Princ. Diagnosis Resilient Syst.},
  volume    = {125},
    pages =	{31:1--31:15},
  series =	{Open Access Series in Informatics (OASIcs)},
  ISBN =	{978-3-95977-356-0},
  ISSN =	{2190-6807},
  year      = {2024}
}

@article{Janowicz2019,
  author  = {Janowicz, Krzysztof and Haller, Armin and Cox, Simon J. D. and Le Phuoc, Danh and Lefran{\c{c}}ois, Maxime},
  title   = {{SOSA}: A Lightweight Ontology for Sensors, Observations, Samples, and Actuators},
  journal = {J. Web Semantics},
  volume  = {56},
  pages   = {1--10},
  year    = {2019}
}

@inproceedings{bozzano2025towards,
  author    = {Bozzano, Marco and Cimatti, Alessandro and Griggio, Alberto and Haifani, Fajar},
  title     = {Towards a Unifying View of Fault Propagation Analyses and Notations},
  booktitle = {Int. Symp. Model-Based Saf. Assessment},
  pages     = {367--382},
  year      = {2025}
}

@article{leite2022automated,
  author  = {Leite, Denis and Martins Jr, Aldonso and Rativa, Diego and De Oliveira, Joao F. L. and Maciel, Alexandre M. A.},
  title   = {An Automated Machine Learning Approach for Real-Time Fault Detection and Diagnosis},
  journal = {Sensors},
  volume  = {22},
  number  = {16},
  pages   = {6138},
  year    = {2022}
}

@article{diedrich2025modeling,
  author  = {Diedrich, Alexander and Krysander, Mattias and Heesch, Rene and Niggemann, Oliver},
  title   = {Modeling Cyber--Physical Systems for Fault Diagnosis},
  journal = {IEEE Trans. Syst., Man, Cybern., Syst.}, 
  year={2025},
  volume={55},
  number={12},
  pages={9266-9279},
}

@misc{openmath_rdf,
  title = {RDF encodings for OpenMath objects and Content Dictionaries},
  url   = {https://openmath.org/om-rdf/}
}

@INPROCEEDINGS{Kunze2024ACDG,
  author={Kunze, Franz C. and Fay, Alexander},
  booktitle={Proc. IEEE Ind. Electron. Soc. Annu. On-Line Conf. (ONCON)}, 
  title={{Dynamic Analysis of Evolving Industrial Alarm Floods Using an Adaptive Causal Directed Graph}}, 
  year={2023},
  pages={1-6},
}

@techreport{AMLAAS2021, 
    author = {{AutomationML e.V.}}, 
    title = {{Interrelation of Asset Administration Shell and AutomationML}}, 
    type = {Position Paper}, 
    year = {2021}, 
    URL={https://www.automationml.org/wp-content/uploads/2021/07/PosPapier_Interrelation-of-AAS-and-AML.pdf}
    }

@article{IDTA02017,
  title  = {{Asset Interfaces Description}},
  author = {{IDTA}},
  number = {02017},
  year   = {2024},
  url    = {https://industrialdigitaltwin.org/wp-content/uploads/2024/01/IDTA-02017-1-0\_Submodel\_Asset-Interfaces-Description.pdf}
}

@article{IDTA02027,
  title  = {{Asset Interfaces Mapping Configuration}},
  author = {{IDTA}},
  number = {02027},
  year   = {2024},
  url    = {https://industrialdigitaltwin.org/wp-content/uploads/2024/06/IDTA-02027-1-0\_Submodel\_AssetInterfacesMappingConfiguration.pdf}
}

\end{document}